\documentclass{aa}

\usepackage{graphicx}
\usepackage{txfonts}
\usepackage{amsmath}
\usepackage{subcaption}
\usepackage{placeins}
\usepackage{xcolor}
\usepackage[colorlinks=true,citecolor=blue!60!black,linkcolor=blue!60!black,urlcolor=blue!60!black]{hyperref}

\newcommand{\kms}{km\,s$^{-1}$\,Mpc$^{-1}$}
\newcommand{\OmH}{\Omega_{\rm M,0}H_0^2}
\newcommand{\logB}{{\log_{10}}B}

\let\linenumbers\nolinenumbers

\begin{document}

   \title{Testing inhomogeneous Einstein--de Sitter and dynamical dark energy cosmologies with cosmic chronometers}
   \titlerunning{Cosmic chronometer tests of late-time cosmologies}

   \author{G. D\'alya\inst{1,2,3}\fnmsep\thanks{Corresponding author: \email{dalya.gergely@ttk.elte.hu}}
        \and A. Pataki\inst{1}
        \and R. L. B\"ottger\inst{4,5}
        \and D. E. R. Kis\inst{6,7}
        \and D. A. K\"odm\"on\inst{1}
        \and B. Hegyi\inst{1}
        \and P. Raffai\inst{1,2}
        }

   \institute{Institute of Physics and Astronomy, ELTE E\"otv\"os Lor\'and University, 1117 Budapest, Hungary
   \and HUN-REN--ELTE Extragalactic Astrophysics Research Group, 1117 Budapest, Hungary
   \and L2IT, Laboratoire des 2 Infinis - Toulouse, Universit\'e de Toulouse, CNRS/IN2P3, UPS, F-31062 Toulouse Cedex 9, France
   \and Department of Physics, University of Miami, Coral Gables, FL 33124, USA
   \and Center for Astrophysics $|$ Harvard \& Smithsonian, 60 Garden St, Cambridge, MA 02138, USA
   \and Theoretical Neuroscience and Complex Systems Research Group, Department of Computational Sciences, HUN-REN Wigner Research Centre for Physics, 1121, Konkoly-Thege Mikl\'os \'ut 29-33, Budapest, Hungary
   \and Pathological and Oncological Division, Doctoral School, Semmelweis University, Budapest, Hungary}

   \date{}

  \abstract
   {Cosmic chronometers (CC) measure the late-time expansion rate without a distance ladder or a sound horizon. They offer an independent test of expansion histories proposed to account for cosmic acceleration.}
   {We ask whether current CC data can distinguish two expansion histories motivated by the inhomogeneous Einstein--de Sitter (iEdS) framework from flat $\Lambda$CDM and flat $w_0w_a$CDM. We also ask whether the data alone require acceleration.}
   {We fit 36 measurements of $H(z)$ at $0.07\le z\le1.965$. We include the published correlations of three DESI DR1 measurements and evaluate stellar population uncertainties for the other 33 points along an iterated flat-$\Lambda$CDM curve. We compare Bayesian evidences and calibrate goodness of fit by refitting simulated data. The two iEdS parametrisations describe the global expansion without assuming a particular distribution of local expansion rates.}
   {The four fits give $\chi^2_{\min}=21.89$--$23.03$. Relative to flat $\Lambda$CDM, we find $\logB=+0.013$, $-0.001$, and $-0.059$ for iEdS($r^2$), iEdS($a_{\rm ph}$), and flat $w_0w_a$CDM, respectively. The corresponding estimates of $H_0$ are $69.6^{+7.8}_{-7.4}$, $70.2^{+9.0}_{-8.1}$, and $73.1^{+9.5}_{-9.3}$\,\kms, compared with $65.3^{+4.8}_{-4.9}$\,\kms\ for flat $\Lambda$CDM. An open matter-only model also fits the data ($\logB=-0.33$). A separate kinematic test finds no significant departure from non-accelerating expansion.}
   {At fixed $H_0$, matter fraction and present deceleration, the two iEdS histories first differ at order $z^2$ for non-zero amplitude. Current CC data do not distinguish them from the dark energy models or establish the physical origin of the expansion. The inferred $H_0$ depends appreciably on the treatment of stellar population uncertainties.}


   \maketitle

\section{Introduction}
\label{sec:intro}

A cosmological constant provides a simple explanation for the accelerated expansion inferred from type Ia supernovae \citep{Riess1998,Perlmutter1999}. In the spatially flat $\Lambda$ cold dark matter ($\Lambda$CDM) model, the Hubble constant inferred from the cosmic microwave background (CMB) \citep{Planck2018} differs by about $5\sigma$ from the Cepheid-calibrated distance ladder estimate \citep{Riess2022,Verde2019,DiValentino2021}. More recently, the DESI DR2 baryon acoustic oscillation (BAO) measurements have prompted renewed interest in a time-dependent dark energy equation of state. For the two-parameter form of \citet{Chevallier2001,Linder2003}, the combination of DESI, CMB, and supernova data favours evolving dark energy over a cosmological constant at $2.8$--$4.2\sigma$, depending on the supernova sample \citep{DESI2025}.

The mean expansion rate can also depend on how structure grows. This dependence arises naturally when averaging Einstein's equations, as in studies of cosmological backreaction \citep[e.g.][]{Buchert2000,Buchert2012}. The averaged expansion rate approximation \citep[AvERA,][]{Racz2017} follows the expansion of regions of different density in simulations. \citet{Pataki2025} tested AvERA with cosmic chronometers (CC) and type Ia supernovae. Related tests of coasting cosmologies have used CC, Pantheon+ supernovae \citep{Brout2022}, and quasars \citep{Raffai2025}.

In the inhomogeneous Einstein--de Sitter (iEdS) framework of \citet{Raffai2026}, faster-expanding regions occupy a growing fraction of the volume. The authors proposed that this change in volume fractions could give rise to transient acceleration without dark energy. They obtained an approximate expression for $H(z)$ and calibrated it to the Planck acoustic scale at fixed physical matter density and $H_0=72.5$\,\kms. Their BAO analysis used a Planck-calibrated sound horizon and a selection of DESI DR2 redshift bins. They also fitted the Pantheon+ sample of Type~Ia supernovae using Cepheid distances from SH0ES for the calibrator hosts \citep{Brout2022,Riess2022}.

Here we test the shape of the proposed expansion history curve with independent data. Cosmic chronometers infer $H(z)$ from differences in the ages of passively evolving galaxies \citep{Jimenez2002,Moresco2022,Moresco2026}. We can thus fit $H_0$ and $\Omega_{\rm M,0}$ freely and reserve the acoustic-scale, Pantheon+, and BAO results of \citet{Raffai2026} for comparison.

We also introduce a second functional form that approaches coasting at late times. The two forms can be made to agree closely at low redshift (Sect.~\ref{sec:matching}). We fit both forms, flat $\Lambda$CDM, and flat $w_0w_a$CDM to 36 CC measurements. An open matter-only model and a separate test of the redshift dependence of $H(z)/(1+z)$ allow us to ask how strongly the data themselves require acceleration.

Section~\ref{sec:ieds} introduces the expansion histories and shows how the two iEdS parametrisations can be matched at low redshift. Section~\ref{sec:data} describes the CC sample and our statistical methods. We present the results in Sect.~\ref{sec:results}, discuss their interpretation in Sect.~\ref{sec:discussion}, and summarise our conclusions in Sect.~\ref{sec:conclusions}.

\section{Cosmological models}
\label{sec:ieds}

\subsection{Effective description of the expansion}
\label{sec:framework}

We fit two iEdS-motivated parametrisations, iEdS($r^2$) and iEdS($a_{\rm ph}$), directly to the CC data. We do not require that a given parameter choice admit a realisation by independently evolving Friedmann regions.

With $a=(1+z)^{-1}$ and $E(z)=H(z)/H_0$, we write
\begin{equation}
\begin{split}
E^2(z)&=\Omega_{\rm M,0}(1+z)^3+(1-\Omega_{\rm M,0})\,f_L(z),\\
f_L(z)&=\exp\!\left[3\!\int_a^1\!\frac{1+w_L(a')}{a'}\,{\rm d}a'\right],
\end{split}
\label{eq:friedmann}
\end{equation}
Here $f_L(0)=1$. We neglect radiation over the observed redshift range and assign the term proportional to $a^{-3}$ to conserved non-relativistic matter. The interpretation of $\Omega_{\rm M,0}$ and hence of $\OmH$ as a measure of the physical matter density depends on this assignment. The effective equation of state $w_L$ describes the remaining contribution to $E^2$. The same $H(z)$ would follow in a flat model with a separately conserved dark energy component with this equation of state.

We obtain the deceleration parameter directly from the fitted curve,
\begin{equation}
q(z)=-1+(1+z)\frac{{\rm d}\ln H}{{\rm d}z}.
\label{eq:q}
\end{equation}

\subsection{iEdS(\texorpdfstring{$r^2$}{r2})}
\label{sec:iedsr2}

\citet{Raffai2026} expanded about curvature-like scaling. At leading order, we treat the relative variance $r^2$ of regional expansion rates as constant over the observed redshift range. We use $r^2$ as a shape parameter in
\begin{equation}
w_L(a)=-\frac13-\frac43\,r^2\left(\frac{a_L}{a}+1\right),\qquad a_L\equiv\frac{\Omega_{\rm M,0}}{1-\Omega_{\rm M,0}},
\label{eq:wr2}
\end{equation}
which gives
\begin{equation}
f_L(z)=e^{-4r^2a_Lz}\,(1+z)^{2(1-2r^2)} .
\label{eq:fLr2}
\end{equation}
In this parametrisation $q_0=\Omega_{\rm M,0}/2-2r^2$. Interpreting $r^2$ as a measured variance of local expansion rates would require a dynamical model. We vary all three parameters freely. The acoustic-scale calibration of \citet{Raffai2026} gave $r^2=0.411$ at fixed $H_0=72.5$\,\kms\ and fixed Planck $\OmH$ \citep[see also][]{RaffaiZenodo}.

In the iEdS framework, $w_L$ must approach $-1/3$ as $a\to\infty$ \citep{Raffai2026}. Since $1+a_L/a\to1$ in Eq.~\eqref{eq:wr2}, this requires $r^2\to0$. We therefore do not extrapolate the constant-$r^2$ approximation into the future.

\subsection{iEdS(\texorpdfstring{$a_{\rm ph}$}{a\_ph})}
\label{sec:iedsaph}

To build the late-time coasting behaviour envisaged by \citet{Raffai2026} into the expansion law, we take the departure of $w_L$ from $-1/3$ to be proportional to $1/a$,
\begin{equation}
w_L(a)=-\frac13-\frac23\left(\frac{a_{\rm ph}}{a}\right),
\label{eq:waph}
\end{equation}
where $a_{\rm ph}>0$ is the scale factor at which $w_L$ crosses the phantom divide, $w_L=-1$. Integration gives
\begin{equation}
f_L(z)=(1+z)^2\,e^{-2a_{\rm ph}z}.
\label{eq:fLaph}
\end{equation}
The logarithmic slope \mbox{$\mathrm{d}\ln f_L/\mathrm{d}\ln a=2(a_{\rm ph}/a-1)$} changes sign from positive to negative at the crossing. Thus $f_L$ has a unique maximum at $a=a_{\rm ph}$. The ratio of the effective term to the matter term scales as \mbox{$(1+z)^{-1}e^{-2a_{\rm ph}z}$}. It vanishes at high redshift and grows monotonically with time. As $a\to\infty$, \mbox{$f_L\propto a^{-2}$} and $\dot a$ tends to a constant. Today \mbox{$w_{L,0}=-1/3-2a_{\rm ph}/3$} and \mbox{$q_0=\Omega_{\rm M,0}/2-a_{\rm ph}(1-\Omega_{\rm M,0})$}.

\subsection{Matching the two histories at low redshift}
\label{sec:matching}

At fixed $H_0$ and $\Omega_{\rm M,0}$, the two expressions for $q_0$ agree when
\begin{equation}
a_{\rm ph}=\frac{2r^2}{1-\Omega_{\rm M,0}}.
\label{eq:matching}
\end{equation}
For such a pair, dividing Eq.~\eqref{eq:fLr2} by Eq.~\eqref{eq:fLaph} gives
\begin{equation}
\begin{split}
\ln\frac{f_L^{(r^2)}(z)}{f_L^{(a_{\rm ph})}(z)}
&=4r^2\big[z-\ln(1+z)\big]\\
&=2r^2z^2+\mathcal{O}(z^3).
\end{split}
\label{eq:ratio}
\end{equation}
Thus the leading difference in the observable itself is
\begin{equation}
\frac{H_{r^2}(z)-H_{a_{\rm ph}}(z)}{H_0}
=(1-\Omega_{\rm M,0})r^2 z^2+\mathcal{O}(z^3).
\end{equation}
For $r^2>0$, Eq.~\eqref{eq:ratio} implies $H_{r^2}>H_{a_{\rm ph}}$ at every $z>0$ for matched curves. This ordering need not hold for independently fitted posterior medians.

\subsection{Comparison and reference models}
\label{sec:comparison}

Each iEdS parametrisation adds one parameter to $(H_0,\Omega_{\rm M,0})$. Neither contains flat $\Lambda$CDM, for which $f_L=1$. Our second comparison model is flat $w_0w_a$CDM. In the Chevallier--Polarski--Linder (CPL) parametrisation \citep{Chevallier2001,Linder2003}, $w(a)=w_0+w_a(1-a)$ and
\begin{equation}
f_L(z)=(1+z)^{3(1+w_0+w_a)}\exp\!\left(-\frac{3w_az}{1+z}\right).
\end{equation}
In the limit $a_{\rm ph}\to0^+$, $w_L\to-1/3$ at every fixed $a>0$. We test this limit separately. It gives the same expansion law as $r^2=0$, $E^2=\Omega_{\rm M,0}(1+z)^3+(1-\Omega_{\rm M,0})(1+z)^2$. This is the background expansion of an open matter-only Friedmann model with $\Omega_{k,0}=1-\Omega_{\rm M,0}$ and $\Omega_\Lambda=0$. We use it as a strictly decelerating reference with the same priors on $H_0$ and $\Omega_{\rm M,0}$ as in the other fits.

\section{Data and methods}
\label{sec:data}

\subsection{Cosmic chronometer data}
\label{sec:ccdata}

The CC method uses the relation \citep{Jimenez2002}
\begin{equation}
H(z)=-\frac{1}{1+z}\,\frac{{\rm d}z}{{\rm d}t},
\end{equation}
where $\mathrm{d}t$ is estimated from the age difference between passively evolving galaxy populations in neighbouring redshift bins. The age indicators used here are the 4000\,\AA\ break (D4000), Lick absorption-line indices, and full-spectrum fitting (FSF). All three depend on the choice of stellar population synthesis (SPS) model and initial mass function (IMF).

We take 32 measurements from Table~1 of \citet{Moresco2026} \citep{Simon2005,Stern2010,Moresco2012,Zhang2014,Moresco2015,Moresco2016,Ratsimbazafy2017,Borghi2022,Tomasetti2023}. Two choices merit explanation. First, the value $69\pm12$\,\kms\ often listed at $z=0.09$ includes an extrapolation of about $4\%$ from $z_{\rm eff}=0.09$ to the present \citep[Sect.~3.4]{Jimenez2003}. We exclude it because it estimates $H_0$. Second, we use only the LEGA-C estimate of \citet{Borghi2022} to avoid possible overlap with the determinations of \citet{Jiao2023} and \citet{Jimenez2023}.

Four more D4000 estimates come from the Southern African Large Telescope (SALT) and DESI DR1. For brightest cluster galaxies (BCGs), \citet{Loubser2025BCG} found $H(0.5)=72.1\pm33.9_{\rm stat}\pm7.3_{\rm syst}$\,\kms. \citet{Loubser2025DESI} used some $360\,000$ passive galaxies to measure $H(z)$ at $z=0.46$, $0.67$, and $0.83$. The final sample spans $0.07\le z\le1.965$ and contains 19 D4000, 16 FSF, and one Lick measurement (Table~\ref{tab:data}).

\subsection{Covariance matrix}
\label{sec:cov}

We write the covariance of the 36 measurements as
\begin{equation}
C=C_{\rm diag}+C_{\rm M20}+C_{\rm DESI}.
\end{equation}
The diagonal of $C_{\rm diag}$ contains the squared errors in Table~\ref{tab:data}. At $z=0.4783$, the quoted $9$\,\kms\ includes both statistical and systematic errors ($2.1$ and $8.8$\,\kms\ in quadrature, \citealt[Table~3]{Moresco2016}). For the SALT BCGs we use only the statistical error here and account for stellar populations in $C_{\rm M20}$.

For the 33 non-DESI points we construct $C_{\rm M20}$ from the correlated SPS and IMF uncertainties of \citet[hereafter M20]{Moresco2020}. We use the public implementation \citep{MorescoCCcov} with the outlier-excluded SPS model and omit the stellar-library and young-component terms. We interpolate the fractional uncertainties linearly in redshift, using the nearest endpoint outside $0.075\le z\le1.475$.

Scaling the fractional M20 errors by the observed rates gives downward fluctuations smaller errors and can bias $H_0$ low \citep{DAgostini1994,Ball2010}. We start with the observed rates, fit flat $\Lambda$CDM and update $C_{\rm M20}$ using the fitted rates. After convergence (six iterations) we fix $C$ for all models (Sect.~\ref{sec:m20tests}).

For DESI DR1, $C_{\rm diag}$ includes only the statistical errors $(0.57,6.39,10.07)$\,\kms\ in order of increasing redshift. We add the systematic errors $(12.32,16.64,15.08)$\,\kms\ in quadrature to obtain $\sigma_{\rm tot}$. Applying the published correlations $(\rho_{12},\rho_{13},\rho_{23})=(0.932,0.830,0.776)$ to the total errors \citep[Sect.~3.3]{Loubser2025DESI} gives the DESI block
\begin{equation}
(C_{\rm DESI})_{ij}=\rho_{ij}\sigma_{{\rm tot},i}\sigma_{{\rm tot},j}
-\delta_{ij}\sigma_{{\rm stat},i}^2,
\end{equation}
where $i,j$ index the DESI points and $\rho_{ii}=1$. The subtraction avoids counting the statistical errors twice. At $z=0.46$ the systematic error is about 22 times the statistical error.

M20 calibrated the SPS and IMF terms for D4000. We assume the same fractional response at each redshift for the 16 FSF measurements and the Lick estimate. Adding these terms may double count part of the SPS uncertainty in some published errors \citep[e.g.][]{Moresco2015,Borghi2022}. The source ledger lists the available error components and the M20 terms separately.

We assume zero covariance between DESI and the other surveys. Table~\ref{tab:sens} tests a shared calibration error, a restriction of M20 to D4000, and reduced M20 coverage where published errors include systematics.

\subsection{Likelihood, priors, and sampling}
\label{sec:likelihood}

For a parameter vector $\boldsymbol{p}$ we use the Gaussian log-likelihood $\ln\mathcal{L}=-\chi^2/2$, where
\begin{equation}
\chi^2=\Delta\boldsymbol{H}^{\rm T}C^{-1}\Delta\boldsymbol{H}.
\end{equation}
The residuals are $\Delta H_i=H_{\rm obs}(z_i)-H_{\rm model}(z_i;\boldsymbol{p})$.
We omit $-\tfrac12\ln[(2\pi)^N\det C]$, which cancels in Bayes factors computed for the same data and covariance. Table~\ref{tab:priors} lists the uniform priors.

\begin{table}
\caption{Uniform priors.}
\label{tab:priors}
\centering\small
\begin{tabular}{l l l}
\hline\hline\noalign{\smallskip}
Parameter & Prior & Models\\
\noalign{\smallskip}\hline\noalign{\smallskip}
$H_0$ [km\,s$^{-1}$\,Mpc$^{-1}$] & $\mathcal{U}[50,90]$ & all\\
$\Omega_{\rm M,0}$ & $\mathcal{U}[0.01,0.99]$ & all\\
$r^2$ & $\mathcal{U}[0,1]$ & iEdS($r^2$)\\
$a_{\rm ph}$ & $\mathcal{U}(0,3]$ & iEdS($a_{\rm ph}$)\\
$w_0$ & $\mathcal{U}[-3,1]$ & $w_0w_a$CDM\\
$w_a$ & $\mathcal{U}[-3,2]$, $w_0+w_a<0$ & $w_0w_a$CDM\\
\noalign{\smallskip}\hline
\end{tabular}
\end{table}

We choose broad ranges for $r^2$ and $a_{\rm ph}$ to sample diverse expansion histories. We test narrower priors in Sect.~\ref{sec:expansion}. For CPL we map the unit square analytically onto the polygon in Fig.~\ref{fig:params}c with uniform density. The cut $w_0+w_a<0$ makes the dark energy to matter density ratio vanish as $a\to0$, though it can remain appreciable at finite redshift near this boundary.

We use the Python package \texttt{dynesty} \citep{Speagle2020} for dynamic nested sampling \citep{Skilling2006,Higson2019} to estimate the posterior and the Bayesian evidence
\begin{equation}
\mathcal{Z}=\int\mathcal{L}(\boldsymbol{p})\,\pi(\boldsymbol{p})\,{\rm d}\boldsymbol{p}.
\end{equation}
Each run starts with 2000 live points and targets $5\times10^5$ effective samples. We merge three independent runs for each model with three or four free parameters. Sampling errors in $\ln\mathcal{Z}$ are $0.006$--$0.009$. Independent quadrature agrees to within about $0.01$ for all four models.

\subsection{Model comparison and goodness of fit}
\label{sec:gof}

We compare models using $\logB=\log_{10}(\mathcal{Z}/\mathcal{Z}_{\Lambda{\rm CDM}})$ relative to flat $\Lambda$CDM. We regard $|\logB|<0.5$ as inconclusive \citep{Jeffreys1961,Kass1995}. We prefer the evidence to information criteria \citep{Akaike1974,Schwarz1978} because it averages the likelihood over the priors in Table~\ref{tab:priors} \citep{Trotta2008}.

We report marginal medians and the 16th and 84th percentiles \citep{Raffai2026}. We distinguish $\chi^2$ at the vector of medians from the minimum $\chi^2_{\min}$. For a bounded non-linear fit to $N$ data points with $k$ parameters, the mean of $\chi^2_{\min}$ can differ from $N-k$ \citep{Andrae2010}. For each model we generate 2000 Gaussian mock data sets about the maximum-likelihood curve with covariance $C$. We refit each within the adopted bounds, keeping $C$ fixed and minimising analytically over $H_0$. We use several starting points for the three extended models.

We whiten the residuals at the best fit using the symmetric positive-definite inverse square root of $C$, so that $\boldsymbol{r}=C^{-1/2}\Delta\boldsymbol{H}$. We apply the Anderson--Darling (AD) statistic \citep{Anderson1952,Anderson1954} to $\boldsymbol{r}$ with a fixed standard normal reference. To check the shape of the residual distribution, we repeat the test after subtracting the mean and dividing by the standard deviation of each observed or simulated residual vector.

To test for redshift dependence, we fit a straight line to $\Delta H(z)$ by generalised least squares (GLS) with covariance $C$, compute the Spearman rank correlation of $\boldsymbol{r}$ with $z$, and count runs of equal sign in the redshift-ordered whitened residuals \citep{Wald1940}. For the last statistic we use the absolute difference between the run count and its expectation conditional on the numbers of positive and negative signs in each fit. We estimate tail probabilities as $(b+1)/2001$, where $b$ counts mock fits at least as extreme as the data in the tail under consideration.

\subsection{Consistency tests}
\label{sec:consistency}

External measurements enter only after the fit. For a quantity $x$ with posterior samples $x_j$ and normalised weights $w_j$, the probability that a CC draw exceeds an independent Gaussian draw with mean $\mu$ and standard deviation $\sigma$ is
\begin{equation}
P=\sum_j w_j\,\Phi\!\left(\frac{x_j-\mu}{\sigma}\right),
\end{equation}
where $\Phi$ is the standard normal cumulative distribution function. We symmetrise asymmetric external errors. For a fixed benchmark, $P$ is the posterior weight above that value. In both cases the equivalent Gaussian offset is \mbox{$|\Delta|=\Phi^{-1}[1-\min(P,1-P)]$}.

For the joint CPL comparison we integrate the CC likelihood over the priors on $H_0$ and $\Omega_{\rm M,0}$ by quadrature. We convolve the resulting $(w_0,w_a)$ posterior with the reflected distribution of weighted samples from each DESI DR2 chain \citep{DESI2025}. This gives the distribution of the difference between independent CC and DESI draws. Let $p$ be the probability mass at densities above the density at zero difference. We report \mbox{$|\Delta|=\Phi^{-1}[(1+p)/2]$}. As a check, we repeat the calculation with Gaussian approximations to the external distributions for correlations $\rho=0,-0.5,-0.9$.

\section{Results}
\label{sec:results}

\begin{table*}
\caption{Parameter constraints, goodness-of-fit, and Bayesian model-comparison statistics from the 36 CC measurements.}
\label{tab:results}
\centering\small\setlength{\tabcolsep}{5pt}
\begin{tabular}{l c c l c c c c c}
\hline\hline\noalign{\smallskip}
Model & $H_0$ & $\Omega_{\rm M,0}$ & Model parameters & $\chi^2$ & $\chi^2_{\min}$ & $p_{\rm AD}$ [\%] & $\ln\mathcal{Z}$ & ${\log_{10}}B$ \\
\noalign{\smallskip}\hline\noalign{\smallskip}
Flat $\Lambda$CDM & $65.3^{+4.8}_{-4.9}$ & $0.361^{+0.078}_{-0.063}$ & -- & 23.06 & 23.03 & 5.7 & $-14.96$ & $0$ \\
iEdS($r^2$) & $69.6^{+7.8}_{-7.4}$ & $0.336^{+0.074}_{-0.062}$ & $r^2=0.55^{+0.30}_{-0.34}$ & 22.86 & 22.20 & 1.4 & $-14.93$ & $+0.013$ \\
iEdS($a_{\rm ph}$) & $70.2^{+9.0}_{-8.1}$ & $0.347^{+0.081}_{-0.067}$ & $a_{\rm ph}=1.80^{+0.79}_{-0.99}$ & 22.75 & 22.33 & 1.5 & $-14.96$ & $-0.001$ \\
Flat $w_0w_a$CDM & $73.1^{+9.5}_{-9.3}$ & $0.321^{+0.088}_{-0.063}$ & $w_0=-1.81^{+0.80}_{-0.68}$, $w_a=-0.59^{+1.56}_{-1.63}$ & 22.41 & 21.89 & 3.0 & $-15.09$ & $-0.059$ \\
\noalign{\smallskip}\hline
\end{tabular}
\tablefoot{Posterior medians and central 68\% intervals. $H_0$ is in km\,s$^{-1}$\,Mpc$^{-1}$. The first $\chi^2$ is evaluated at the marginal medians. Sampler uncertainties are 0.006--0.009 in $\ln\mathcal{Z}$ ($\approx 0.005$ in ${\log_{10}}B$), and the log-evidences are checked by independent quadrature. The AD statistic compares symmetrically whitened maximum-likelihood residuals with a fixed standard normal, with its null distribution calibrated by refitting the mocks. $\ln\mathcal{Z}$ omits the common Gaussian normalisation.}
\end{table*}

\subsection{Parameter constraints and goodness of fit}
\label{sec:constraints}

\begin{figure*}
\centering
\includegraphics[width=0.85\textwidth]{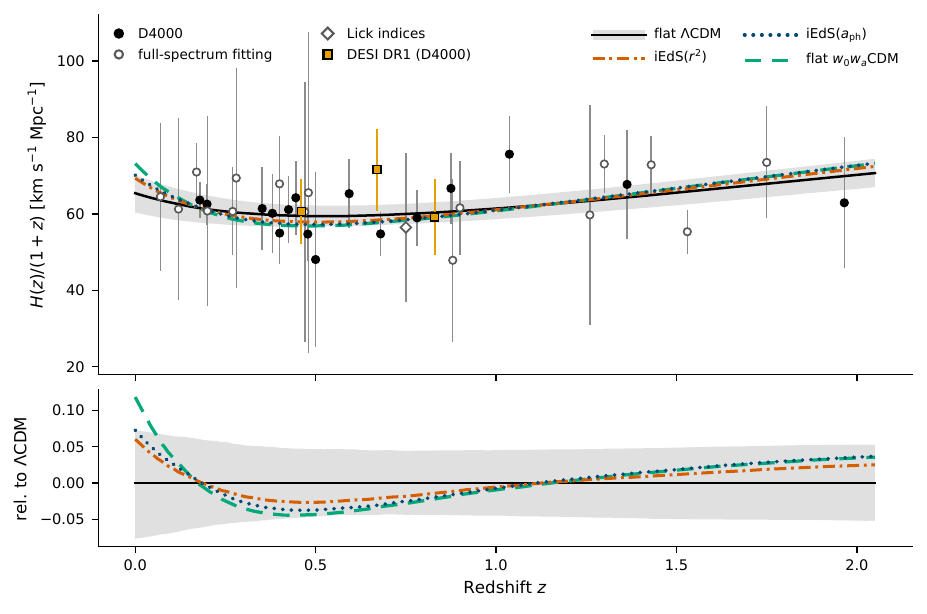}
\caption{Expansion rate from cosmic chronometers. \emph{Upper panel.} Symbols distinguish the age indicators and the three DESI DR1 measurements. Error bars show $\sqrt{C_{ii}}/(1+z)$. Curves give pointwise medians from 4000 posterior resamples for flat $\Lambda$CDM (solid), iEdS($r^2$) (dash-dotted), iEdS($a_{\rm ph}$) (dotted), and CPL (dashed). The grey band shows the central 68\% interval for flat $\Lambda$CDM. Where $H(z)/(1+z)=\dot a$ increases towards $z=0$, the expansion accelerates. \emph{Lower panel.} Fractional deviations from the flat $\Lambda$CDM median.}
\label{fig:Hz}
\end{figure*}

Figure~\ref{fig:Hz} shows how rapidly the curves separate as we approach $z=0$. Consider the two fits that give the lowest and highest $H_0$. At our nearest measurement, $z=0.07$, the full weighted samples give median rates of $67.92$\,\kms\ for flat $\Lambda$CDM and $72.03$\,\kms\ for CPL. Over the short extrapolation to the present, the relative difference nearly doubles, from $6.05\%$ to $11.93\%$.

The two iEdS medians, $69.6$\,\kms\ for iEdS($r^2$) and $70.2$\,\kms\ for iEdS($a_{\rm ph}$), lie between the flat $\Lambda$CDM and CPL estimates of $65.3$ and $73.1$\,\kms\ (Table~\ref{tab:results}). The CPL posterior extends almost to the upper prior limit of $90$\,\kms, with $9.6\%$ of its mass above $85$\,\kms\ and $3.3\%$ above $88$\,\kms. Widening the uniform $H_0$ prior from $[50,90]$ to $[40,110]$ in the quadrature check shifts the median from 73.11 to 74.19 and the 84th percentile from 82.60 to 85.44\,\kms.

The CPL likelihood peaks at the upper bound $w_a=2$, with \mbox{$w_0+w_a\simeq-0.174$}. Moving from the marginal medians to this maximum lowers $\chi^2$ only slightly, from $22.41$ to $21.89$.

For all four models the data scatter less about the fitted curves than we would expect from the quoted errors and correlations. Only $6.9$--$7.6\%$ of mock refits yield $\chi^2_{\min}$ as low as observed ($21.89$--$23.03$). The mock means are $34.0$, $33.4$, $33.3$, and $32.9$ in the order of Table~\ref{tab:results} (for CPL, $N-k=32$).

This small scatter helps explain the low Anderson--Darling probabilities ($5.7$, $1.4$, $1.5$, and $3.0\%$, respectively). The whitened residuals have standard deviations of $0.79$--$0.81$, compared with mock averages of $0.96$--$0.98$. After centring each vector and scaling it to unit variance, the AD probabilities rise to $8.4$--$21.2\%$.

We see no systematic drift with redshift. The GLS slopes satisfy $|\beta_z|\le0.94$\,\kms\ per unit redshift ($p=21$--$56\%$), and the Spearman coefficients satisfy $|\rho_{\rm S}|\le0.035$ ($p=75$--$95\%$). We count $21$--$23$ runs of equal sign where we expect about 19 ($p=16$--$48\%$).

Separating the two blocks of $C$ at the same best fit reveals where the low scatter comes from. In flat $\Lambda$CDM the 33 non-DESI rates contribute 15.21 to $\chi^2_{\min}$, about half the mean of 31.30 in the 2000 refits. The three DESI rates contribute 7.82, nearly three times the expected 2.70. These three points account for 30--34\% of $\chi^2_{\min}$ across the four fits. Of 100\,000 additional flat-$\Lambda$CDM refits, only 238 give a DESI share of at least the observed 34.0\%. We chose this diagnostic after inspecting the residuals, so the comparison is exploratory.

\subsection{Model comparison and tests of acceleration}
\label{sec:modelcomparison}

The Bayesian evidence hardly distinguishes the four models. Relative to flat $\Lambda$CDM, we find $\logB=+0.013$ for iEdS($r^2$), $-0.001$ for iEdS($a_{\rm ph}$), and $-0.059$ for CPL. Even the open matter-only model, which never accelerates, gives $\chi^2_{\min}=24.96$, just $1.93$ above flat $\Lambda$CDM. It yields $H_0=58.7^{+3.4}_{-3.5}$\,\kms\ and $\logB=-0.33$, also inconclusive on the Jeffreys scale.

We can ask more directly whether the data require acceleration. The ordinate in Fig.~\ref{fig:Hz} is $\dot a=H(z)/(1+z)$. Since redshift decreases with time, a negative slope indicates acceleration. How much worse would the fit be if we excluded all such slopes?

We fit a piecewise linear curve to $\dot a(z)$ twice, first allowing any slope and then requiring every slope to be non-negative. With four and five evenly spaced knots over the observed range, $\chi^2_{\min}$ increases by $1.43$ and $4.36$, respectively. Placing more knots at low redshift, at \mbox{$z=(0.07,0.25,0.45,0.65,1,1.965)$}, gives $\Delta\chi^2=5.06$.

To calibrate this likelihood-ratio test, we simulate 2000 Gaussian data sets with covariance $C$ for each grid and each of two non-accelerating histories. Constant $\dot a$ gives the least favourable case, since adding any allowed slope vector cannot increase the distance to the set of allowed fits. The resulting $p$-values are $0.46$, $0.20$, and $0.25$ in order of increasing knot number. Simulating about the best non-accelerating fit (the plug-in estimate) gives $0.27$, $0.11$, and $0.13$. No grid excludes non-accelerating expansion at the $5\%$ level. The test has little sensitivity to changes on scales smaller than the knot spacing and cannot probe $z<0.07$.

\subsection{Model-specific parameters}
\label{sec:modelparams}

\begin{figure*}
\centering
\includegraphics[width=0.95\textwidth]{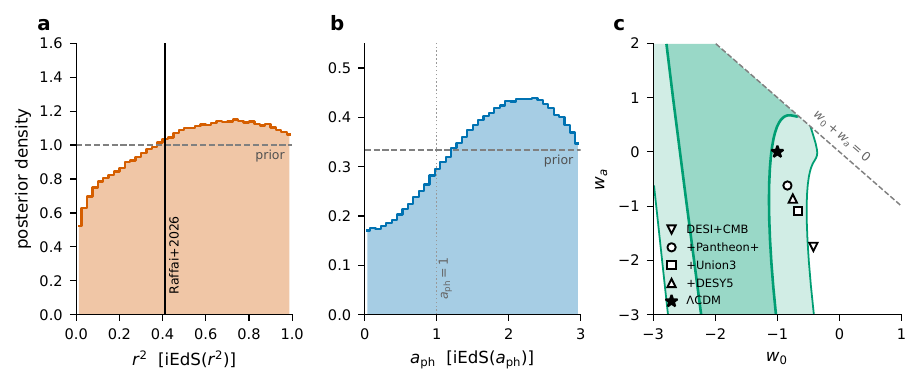}
\caption{Constraints on the extra parameters. The solid vertical line in (a) marks the acoustic-scale calibration of $r^2$ by \citet{Raffai2026}. The dotted line in (b) marks $a_{\rm ph}=1$, a crossing of $w_L=-1$ today. Horizontal dashed lines show the prior densities. Panel (c) shows the 68\% and 95\% highest-density regions of the CC posterior for CPL, the $\Lambda$CDM point, and the DESI DR2 point estimates \citep{DESI2025}. The dashed diagonal marks the prior boundary $w_0+w_a=0$.}
\label{fig:params}
\end{figure*}

Both iEdS fits allow a wide range of shapes for $H(z)$ (Fig.~\ref{fig:params}a,b). In each case the shape parameter correlates positively with $H_0$. For iEdS($r^2$) we find $r^2=0.55^{+0.30}_{-0.34}$, with $55.9\%$ of the probability above $0.5$. The acoustic-scale value $r^2=0.411$ of \citet{Raffai2026} lies just $0.40\sigma$ from our estimate.

Our estimate of $a_{\rm ph}=1.80^{+0.79}_{-0.99}$ would place the median crossing of $w_L=-1$ in the future if we extended the parametrisation beyond today. The prior already assigns $66.7\%$ probability to $a_{\rm ph}>1$. The chronometers raise this to $78.6\%$.

For CPL we find $w_0=-1.81^{+0.80}_{-0.68}$ and $w_a=-0.59^{+1.56}_{-1.63}$. The joint posterior spans much of the allowed region (Fig.~\ref{fig:params}c), reaching $w_0+w_a=0$ and both lower prior limits. We find $15.3\%$ of its mass at $w_0<-2.5$ and $10.3\%$ at $w_a<-2.5$.

The CC contour through the $\Lambda$CDM point $(-1,0)$ encloses $73.6\%$ of the probability ($1.12\sigma$). The DESI+CMB central estimate lies further out, on the $96.7\%$ contour. With supernovae included, the three estimates lie on contours enclosing $84.2$--$91.3\%$. Here we use only the DESI central values of $(w_0,w_a)$. Section~\ref{sec:consresults} and Table~\ref{tab:cons_specific} account for their uncertainties and correlation.

\subsection{Consistency with external results}
\label{sec:consresults}

\begin{table}
\caption{Consistency of the CC posteriors with Planck 2018 and SH0ES, in units of the Gaussian-equivalent $\sigma$.}
\label{tab:cons_general}
\centering\small
\begin{tabular}{l c c c}
\hline\hline\noalign{\smallskip}
 & \multicolumn{2}{c}{$H_0$} & $\Omega_{\rm M,0}H_0^2$\\
Model & Planck $\Lambda$CDM & SH0ES & Planck $\Lambda$CDM\\
\noalign{\smallskip}\hline\noalign{\smallskip}
Flat $\Lambda$CDM & 0.41 & 1.58 & 0.59 \\
iEdS($r^2$) & 0.29 & 0.42 & 0.91 \\
iEdS($a_{\rm ph}$) & 0.33 & 0.31 & 1.25 \\
Flat $w_0w_a$CDM & 0.60 & 0.01 & 1.31 \\
\noalign{\smallskip}\hline
\end{tabular}
\tablefoot{References: $H_0=67.32\pm0.54$\,km\,s$^{-1}$\,Mpc$^{-1}$ (Planck 2018 $\Lambda$CDM, as adopted by \citealt{Raffai2026}); $H_0=73.04\pm1.04$\,km\,s$^{-1}$\,Mpc$^{-1}$ \citep{Riess2022}; $\Omega_{\rm m}h^2=0.14314$ (best fit) with the marginalised uncertainty $\pm0.0011$ \citep{Planck2018}, i.e.\ $\Omega_{\rm M,0}H_0^2=1431\pm11$\,km$^2$\,s$^{-2}$\,Mpc$^{-2}$, the value imposed by \citet{Raffai2026}.}
\end{table}

\begin{figure*}
\centering
\includegraphics[width=0.9\textwidth]{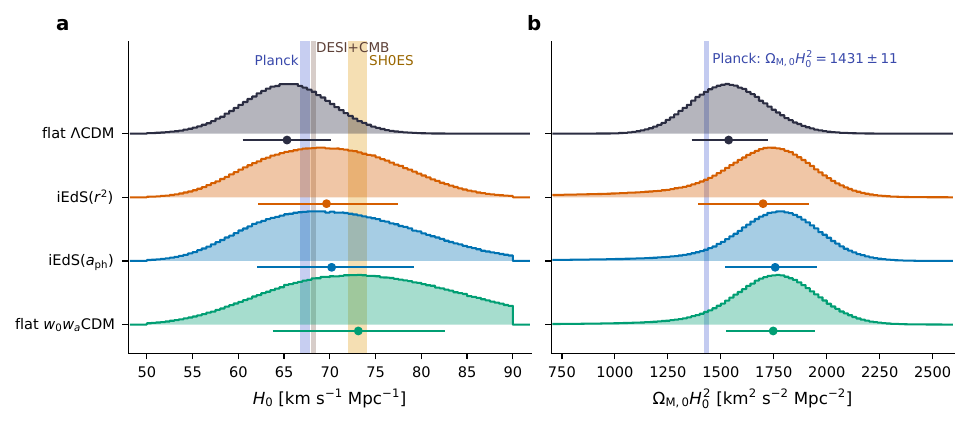}
\caption{CC posteriors for $H_0$ (a) and $\OmH$ (b), scaled to equal peak height. Points and bars give medians and central 68\% intervals from the full samples. Panel (b) omits up to $2.9\%$ of the probability in the tails. Shading marks the Planck 2018 flat-$\Lambda$CDM estimates in both panels and the DESI DR2+CMB (flat $\Lambda$CDM) and SH0ES estimates in (a).}
\label{fig:consistency}
\end{figure*}

Figure~\ref{fig:consistency}a shows why all four $H_0$ posteriors are compatible with both Planck 2018 and SH0ES. The uncertainty from chronometers alone is comparable to the separation between the two estimates. The largest offset, between flat $\Lambda$CDM and SH0ES, is $1.58\sigma$ (Table~\ref{tab:cons_general}). For flat $\Lambda$CDM the CC and DESI DR2+CMB estimates differ by $0.59\sigma$ in $H_0$ and $0.90\sigma$ in $\Omega_{\rm M,0}$ (Table~\ref{tab:cons_specific}).

Our iEdS($r^2$) estimate of $H_0$ lies within $0.41\sigma$ of each of the three benchmarks of \citet{Raffai2026}. In their acoustic-scale calibration they fixed both $H_0$ and $\OmH$, which we fit freely. Their parameter combination gives $\chi^2=25.77$ for our sample.

All four fits put the median $\OmH$ above the Planck 2018 flat-$\Lambda$CDM value of $1431\pm11$ (Fig.~\ref{fig:consistency}b). In the same units of km$^2$\,s$^{-2}$\,Mpc$^{-2}$, we find $1537^{+183}_{-175}$ for flat $\Lambda$CDM, $1699^{+215}_{-306}$ for iEdS($r^2$), $1757^{+197}_{-235}$ for iEdS($a_{\rm ph}$), and $1747^{+196}_{-222}$ for CPL. Given the $12$--$15\%$ CC uncertainties, the offsets amount to $0.59$--$1.31\sigma$. For iEdS this comparison assumes the matter assignment in Sect.~\ref{sec:framework}.

The distinction between a point estimate and a posterior matters most for DESI+CMB. Its central value lies on the $96.7\%$ CC contour (Fig.~\ref{fig:params}c), yet the joint offset in $(w_0,w_a)$ is only $1.49\sigma$ when we draw from both posteriors. Across the four DESI combinations the joint offsets range from $1.25$ to $1.49\sigma$. The largest one-dimensional offset is $1.76\sigma$ in $w_0$ for DESI+CMB.

\begin{table*}
\caption{Consistency of the CC constraints with external results by cosmological model.}
\label{tab:cons_specific}
\centering\small\setlength{\tabcolsep}{3pt}
\renewcommand{\arraystretch}{1.12}
\begin{minipage}[t]{0.483\linewidth}
\begin{tabular*}{\linewidth}[t]{@{\extracolsep{\fill}}llcc@{}}
\hline\hline
\multicolumn{4}{c}{\textit{Flat $\Lambda$CDM}}\\[2pt]
\hline
Parameter & External data & Value & $|\Delta|$\\[1pt]
\hline\noalign{\smallskip}
$H_0$ & DESI DR2+CMB & $68.17\pm0.28$ & $0.59$\\
$H_0$ & Pantheon+ (R26) & $72.54\pm0.96$ & $1.48$\\[5.6pt]
$\Omega_{\rm M,0}$ & DESI DR2+CMB & $0.3027\pm0.0036$ & $0.90$\\
$\Omega_{\rm M,0}$ & Planck 2018 & $0.3153\pm0.0073$ & $0.69$\\[5.6pt]
$z_{\rm t}$ & DESI DR2 BAO (R26) & $0.672$ & $0.96$\\
\noalign{\smallskip}\hline
\end{tabular*}
\end{minipage}\hfill%
\begin{minipage}[t]{0.483\linewidth}
\begin{tabular*}{\linewidth}[t]{@{\extracolsep{\fill}}llcc@{}}
\hline\hline
\multicolumn{4}{c}{\textit{iEdS($r^2$)}}\\[2pt]
\hline
Parameter & External data & Value & $|\Delta|$\\[1pt]
\hline\noalign{\smallskip}
$H_0$ & CMB $\theta_{\rm MC}$ (R26) & $72.50$ & $0.36$\\
$H_0$ & Pantheon+ (R26) & $72.67\pm0.99$ & $0.37$\\
$H_0$ & DESI DR2 BAO (R26) & $72.94\pm0.38$ & $0.41$\\
$r^2$ & CMB $\theta_{\rm MC}$ (R26) & $0.411$ & $0.40$\\
$q_0$ & CMB $\theta_{\rm MC}$ (R26) & $-0.69$ & $0.32$\\
$z_{\rm t}$ & DESI DR2 BAO (R26) & $0.782$ & $1.74$\\
\noalign{\smallskip}\hline
\end{tabular*}
\end{minipage}
\par\medskip
\begin{tabular*}{\linewidth}{@{\extracolsep{\fill}}lcc@{\hspace{12pt}}cc@{\hspace{12pt}}cc@{\hspace{12pt}}cc@{\hspace{12pt}}c@{}}
\hline\hline
\multicolumn{10}{c}{\textit{Flat $w_0w_a$CDM (CPL)}}\\[2pt]
\hline
 & \multicolumn{2}{c}{$H_0$} & \multicolumn{2}{c}{$\Omega_{\rm M,0}$} & \multicolumn{2}{c}{$w_0$} & \multicolumn{2}{c}{$w_a$} & $(w_0,w_a)$\\
External data & Value & $|\Delta|$ & Value & $|\Delta|$ & Value & $|\Delta|$ & Value & $|\Delta|$ & Joint $|\Delta|$\\[1pt]
\hline\noalign{\smallskip}
DESI+CMB & $63.6^{+1.6}_{-2.1}$ & $1.00$ & $0.353\pm0.021$ & $0.38$ & $-0.42\pm0.21$ & $1.76$ & $-1.75\pm0.58$ & $0.65$ & $1.49$\\[2pt]
DESI+CMB+Pantheon+ & $67.51\pm0.59$ & $0.58$ & $0.3114\pm0.0057$ & $0.13$ & $-0.838\pm0.055$ & $1.22$ & $-0.62^{+0.22}_{-0.19}$ & $0.02$ & $1.25$\\[2pt]
DESI+CMB+Union3 & $65.91\pm0.84$ & $0.75$ & $0.3275\pm0.0086$ & $0.08$ & $-0.667\pm0.088$ & $1.45$ & $-1.09^{+0.31}_{-0.27}$ & $0.27$ & $1.42$\\[2pt]
DESI+CMB+DESY5 & $66.74\pm0.56$ & $0.66$ & $0.3191\pm0.0056$ & $0.02$ & $-0.752\pm0.057$ & $1.33$ & $-0.86^{+0.23}_{-0.20}$ & $0.15$ & $1.36$\\[2pt]
\hline
\multicolumn{9}{@{}l}{Fixed $\Lambda$CDM reference, $(w_0,w_a)=(-1,0)$} & $1.12$\\[1pt]
\hline
\end{tabular*}
\tablefoot{Values are external estimates or fixed benchmarks. We give $H_0$ in \kms\ and $|\Delta|$ in Gaussian-equivalent units of $\sigma$. R26 denotes \citet{Raffai2026}, who fixed $H_0$ for the iEdS acoustic-scale calibration. DESI denotes DESI DR2. The DESI+CMB combinations use the values in Table~V of \citet{DESI2025}. We derive joint $(w_0,w_a)$ offsets from differences between independent draws from the CC posterior and the published weighted DESI chains (Sect.~\ref{sec:consistency}). For the fixed $\Lambda$CDM point we use the CC posterior alone.}
\end{table*}

\subsection{Expansion history}
\label{sec:expansion}

The two iEdS fits give almost identical estimates of the present deceleration parameter, $q_0=-0.93^{+0.68}_{-0.62}$ for iEdS($r^2$) and $-0.95^{+0.69}_{-0.67}$ for iEdS($a_{\rm ph}$). Flat $\Lambda$CDM gives a much tighter constraint, $-0.46^{+0.12}_{-0.09}$, while CPL allows the widest range, $-1.31^{+0.88}_{-0.85}$.

The two iEdS fits start from quite different prior probabilities of acceleration. In iEdS($r^2$) the probability of $q_0<0$ rises from about $88\%$ under the prior to $96.3\%$ in the posterior. In iEdS($a_{\rm ph}$) it rises from $68\%$ to $95.6\%$. With narrower priors, $r^2\le0.25$ and $a_{\rm ph}\le1$, the posterior probabilities fall to $80.3\%$ and $79.3\%$, respectively. For flat $\Lambda$CDM the probability rises from about $67\%$ to $99.9\%$, and for CPL from $58\%$ to $94.7\%$.

Every weighted draw with $q_0<0$ has a past transition from deceleration to acceleration. We locate the most recent one, $z_{\rm t}$, by solving $q(z)=0$ analytically for flat $\Lambda$CDM and iEdS($a_{\rm ph}$), and by bisection up to $z=25$ for iEdS($r^2$) and CPL. Transitions outside $0.07\le z\le1.965$ rely on extrapolation. In a further $2.8\%$ of CPL draws, acceleration has already ended.

For histories that accelerate today, all four fits place the onset of acceleration near $z=0.5$. In the order of Table~\ref{tab:results}, the medians are $0.53$, $0.51$, $0.50$, and $0.48$, with central $68\%$ intervals of $[0.37,0.68]$, $[0.41,0.62]$, $[0.42,0.60]$, and $[0.40,0.57]$. The CC estimates lie below the DESI DR2 BAO benchmarks of \citet{Raffai2026} by $1.74\sigma$ for iEdS($r^2$) and $0.96\sigma$ for flat $\Lambda$CDM. Their iEdS acoustic-scale value $q_0=-0.69$ lies $0.32\sigma$ from our estimate.

\section{Discussion}
\label{sec:discussion}

Two matched iEdS histories can be difficult to distinguish at either end of the observed redshift range, for different reasons. Consider a pair with the same $H_0$ and $\Omega_{\rm M,0}=1/3$. For $r^2=1/2$, the matching relation in Sect.~\ref{sec:matching} gives $a_{\rm ph}=1.5$. The curves have the same slope at $z=0$ and differ by only $0.14\%$ at $z=0.07$. By $z=0.67$, $H_{r^2}$ exceeds $H_{a_{\rm ph}}$ by $2.52\%$. At higher redshift the matter term comes to dominate $H^2$, bringing the difference back down to $0.44\%$ at $z=1.965$.

How can all four fits favour acceleration today when the chronometers allow non-accelerating expansion? The kinematic test probes the slopes within the measured interval. To infer $q_0$ we must also extrapolate from $z=0.07$ to the present. The form we choose for $H(z)$ already influences the answer. In iEdS($r^2$), for instance, $q_0<0$ whenever $r^2>\Omega_{\rm M,0}/4$. Even before we fit a single chronometer, this condition holds over $87.5\%$ of the prior volume in Table~\ref{tab:priors}.

\subsection{Sensitivity to the error model}
\label{sec:m20tests}

Omitting the three DESI rates raises the flat-$\Lambda$CDM median $H_0$ from $65.30$ to $69.00$\,\kms. If we keep them but treat their systematic errors as fractional calibration uncertainties, we obtain $66.84$\,\kms\ (Table~\ref{tab:sens}). Neither change clearly favours any model.

To check for bias towards flat $\Lambda$CDM, we rescale the M20 uncertainties iteratively with each iEdS history and CPL in turn. Refitting all four models with each covariance shifts $\logB$ by at most $0.009$ and the median $H_0$ by at most $0.20$\,\kms\ from the baseline quadrature results.

Restricting M20 to D4000 has a larger effect, raising the flat-$\Lambda$CDM median $H_0$ to $67.01$\,\kms. Scaling M20 by the observed rates lowers it to $63.33$\,\kms. The Bayes factors remain inconclusive throughout (Appendix~\ref{app:errors}).

The small scatter in the non-DESI sample might suggest that the errors are too large. Reducing all 36 errors together would, however, worsen the DESI discrepancy. Interpreting this difference requires more information on shared age calibrations and sample overlap.

\subsection{Comparison with AvERA}

The comparison with AvERA turns out to depend on the same three DESI DR1 measurements. Using 33 chronometers, \citet{Pataki2025} found a weak preference for flat $\Lambda$CDM over four AvERA cosmologies. We refit their simulated expansion histories to our 36 measurements, using the same covariance and $H_0$ prior as in the iEdS fits.

For the four AvERA histories we obtain $-0.91\leq\logB\leq-0.70$ relative to flat $\Lambda$CDM. The full sample thus favours both iEdS parametrisations over all four AvERA histories by Bayes factors of about 5--8. Omitting the three DESI rates removes this preference.

\subsection{Physical interpretation}

Two mechanisms that predict the same $H(z)$ at the 36 observed redshifts give identical CC likelihoods. To attribute the acceleration to inhomogeneities, we would need to derive the iEdS expansion law from their dynamics and show that differential galaxy ages trace the volume expansion rate. The latter depends on the relation between redshift and averaging time and on galaxy selection along the light cone \citep{Rasanen2009,Koksbang2021}.

\section{Conclusions}
\label{sec:conclusions}

We find that both iEdS parametrisations fit the 36 chronometer measurements at $0.07\le z\le1.965$ as well as flat $\Lambda$CDM and flat $w_0w_a$CDM. Even the best fit improves on flat $\Lambda$CDM by only $\Delta\chi^2=1.14$. The Bayes factors remain inconclusive for every covariance prescription we tested.

We obtain $H_0=69.6^{+7.8}_{-7.4}$\,\kms\ for iEdS($r^2$) and $70.2^{+9.0}_{-8.1}$\,\kms\ for iEdS($a_{\rm ph}$). The medians differ by less than $1$\,\kms. Indeed, at fixed $H_0$ and $\Omega_{\rm M,0}$ the two histories agree to first order in $z$ if \mbox{$a_{\rm ph}=2r^2/(1-\Omega_{\rm M,0})$}. None of the four fits can distinguish between Planck and SH0ES.

All four fits favour acceleration today, but the strength of this inference depends on the priors and on how we extrapolate below $z=0.07$. Within the observed interval the chronometers still allow non-accelerating expansion. Distinguishing these histories will require better control of stellar population uncertainties. To learn what drives the expansion we will also need predictions beyond $H(z)$.

\section*{Data availability}
Our CC data, covariance matrices, code, weighted posterior samples, tables, figures, and two-parameter DESI DR2 projections are on Zenodo (v1.0.0, \href{https://doi.org/10.5281/zenodo.25496110}{\texttt{10.5281/zenodo.25496110}}). The \href{https://data.desi.lbl.gov/doc/papers/dr2/}{full DESI chains} are public. We adapted code from \citet{Pataki2025} (\href{https://doi.org/10.5281/zenodo.15478706}{Zenodo}) and \citet{Raffai2026} (\href{https://doi.org/10.5281/zenodo.18290574}{Zenodo}).

\section*{AI disclosure}
We used GPT-6.3 Astra, Gemini Neon and Claude Opus 5.5 to help check the analysis, prepare figures, and draft and revise parts of the manuscript.

\begin{acknowledgements}
The work of GD and AP was supported by the PHC BALATON 2025 (52886UM) and 2024-1.2.5-T\'ET grants. GD acknowledges the OSCARS project, which has received funding from the European Commission's Horizon Europe Research and Innovation programme under grant agreement No.~101129751. The authors acknowledge the support of the National Research, Development and Innovation Office (NKFIH, Hungary) research grant 2026-4.1.1-MISSZIÓK-2026-00005. This work made use of the \texttt{dynesty} \citep{Speagle2020}, \texttt{NumPy} \citep{Harris2020}, and \texttt{SciPy} \citep{Virtanen2020} packages.
\end{acknowledgements}

\bibliographystyle{aa}
\bibliography{cc-ieds}

\begin{appendix}
\section{Cosmic chronometer data}
\label{app:data}

We use the 25 November 2026 snapshot of our compilation, with the selection in Sect.~\ref{sec:ccdata}. Two entries follow the values tabulated by \citet{Moresco2026}. For the BOSS rate $92.8\pm12.9$\,\kms, \citet[Table~3]{Moresco2016} give $z=0.4497$ in place of $0.445$. At $z=0.48$, Table~2 of the preprint of \citet{Stern2010} gives an error of $60$\,\kms\ in place of $62$\,\kms. Substituting these values one at a time and recomputing the covariance changes each median $H_0$ by less than $0.02$\,\kms\ and each $\logB$ by less than $0.002$.

\begin{table}[h!]
\caption{The 36 CC measurements of $H(z)$ used in the likelihood.}
\label{tab:data}
\centering\footnotesize\setlength{\tabcolsep}{4pt}
\begin{tabular}{l r r l l}
\hline\hline\noalign{\smallskip}
$z$ & $H(z)$ & $\sigma_{H}$ & Method & Reference\\
\noalign{\smallskip}\hline\noalign{\smallskip}
0.07 & 69 & 19.6 & FSF & \citet{Zhang2014}\\
0.12 & 68.6 & 26.2 & FSF & \citet{Zhang2014}\\
0.17 & 83 & 8 & FSF & \citet{Simon2005}\\
0.179 & 75 & 4 & D4000 & \citet{Moresco2012}\\
0.199 & 75 & 5 & D4000 & \citet{Moresco2012}\\
0.2 & 72.9 & 29.6 & FSF & \citet{Zhang2014}\\
0.27 & 77 & 14 & FSF & \citet{Simon2005}\\
0.28 & 88.8 & 36.6 & FSF & \citet{Zhang2014}\\
0.352 & 83 & 14 & D4000 & \citet{Moresco2012}\\
0.38 & 83 & 13.5 & D4000 & \citet{Moresco2016}\\
0.4 & 95 & 17 & FSF & \citet{Simon2005}\\
0.4004 & 77 & 10.2 & D4000 & \citet{Moresco2016}\\
0.425 & 87.1 & 11.2 & D4000 & \citet{Moresco2016}\\
0.445 & 92.8 & 12.9 & D4000 & \citet{Moresco2016}\\
0.46 & 88.48 & 0.57$^{a}$ & D4000 & \citet{Loubser2025DESI}\\
0.47 & 89 & 49.6 & FSF & \citet{Ratsimbazafy2017}\\
0.4783 & 80.9 & 9 & D4000 & \citet{Moresco2016}\\
0.48 & 97 & 62 & FSF & \citet{Stern2010}\\
0.5 & 72.1 & 33.9$^{b}$ & D4000 & \citet{Loubser2025BCG}\\
0.593 & 104 & 13 & D4000 & \citet{Moresco2012}\\
0.67 & 119.45 & 6.39$^{a}$ & D4000 & \citet{Loubser2025DESI}\\
0.68 & 92 & 8 & D4000 & \citet{Moresco2012}\\
0.75 & 98.8 & 33.6 & Lick & \citet{Borghi2022}\\
0.781 & 105 & 12 & D4000 & \citet{Moresco2012}\\
0.83 & 108.28 & 10.07$^{a}$ & D4000 & \citet{Loubser2025DESI}\\
0.875 & 125 & 17 & D4000 & \citet{Moresco2012}\\
0.88 & 90 & 40 & FSF & \citet{Stern2010}\\
0.9 & 117 & 23 & FSF & \citet{Simon2005}\\
1.037 & 154 & 20 & D4000 & \citet{Moresco2012}\\
1.26 & 135 & 65 & FSF & \citet{Tomasetti2023}\\
1.3 & 168 & 17 & FSF & \citet{Simon2005}\\
1.363 & 160 & 33.6 & D4000 & \citet{Moresco2015}\\
1.43 & 177 & 18 & FSF & \citet{Simon2005}\\
1.53 & 140 & 14 & FSF & \citet{Simon2005}\\
1.75 & 202 & 40 & FSF & \citet{Simon2005}\\
1.965 & 186.5 & 50.4 & D4000 & \citet{Moresco2015}\\
\noalign{\smallskip}\hline
\end{tabular}
\tablefoot{Both $H(z)$ and $\sigma_H$ are in \kms. For the 32 unmarked entries we retain the published errors, including any systematic contributions. At $z=0.4783$, for example, $\sigma_H=9$\,\kms\ combines statistical and systematic errors of $2.1$ and $8.8$\,\kms\ in quadrature. We add the M20 covariance to the 33 non-DESI measurements (Sect.~\ref{sec:cov}). FSF denotes full-spectrum fitting.
\tablefoottext{a}{DESI DR1. We list only the statistical errors. The covariance includes the systematic errors of $12.32$, $16.64$, and $15.08$\,\kms\ in order of increasing $z$, together with the published correlations.}
\tablefoottext{b}{SALT BCGs. We list only the statistical error. The published result is $72.1\pm33.9_{\rm stat}\pm7.3_{\rm syst}$\,\kms.}}
\end{table}
\newpage
\section{Sensitivity to the error model}
\label{app:errors}

Table~\ref{tab:blocks} separates the contributions to the joint fit. For the ratio $\chi^2_{\rm DESI}/\chi^2_{\min}$ we use $10^5$ additional Gaussian simulations about the best-fitting flat $\Lambda$CDM curve. We hold the covariance fixed and refit $H_0$ and $\Omega_{\rm M,0}$ in each simulation.

\begin{table}[h!]
\caption{Contributions to $\chi^2_{\min}$ in the data and means over 2000 refits per model.}
\label{tab:blocks}
\centering\footnotesize\setlength{\tabcolsep}{5pt}
\begin{tabular}{lrrrr}
\hline\hline
 & \multicolumn{2}{c}{Non-DESI (33)} & \multicolumn{2}{c}{DESI (3)}\\
Model & Data & Mean & Data & Mean\\\hline
Flat $\Lambda$CDM & 15.21 & 31.30 & 7.82 & 2.70 \\
iEdS($r^2$) & 15.42 & 30.66 & 6.77 & 2.73 \\
iEdS($a_{\rm ph}$) & 15.65 & 30.59 & 6.67 & 2.69 \\
Flat $w_0w_a$CDM & 14.96 & 30.37 & 6.93 & 2.57 \\
\hline
\end{tabular}
\end{table}

The DESI systematic errors are each about $13.93\%$ of the measured rate. In the fractional model we replace the systematic block $S$ in Eq.~(13) by $FSF$, with $F_{ii}=H_{\rm ref}(z_i)/H_{\rm obs}(z_i)$ and zero off-diagonal entries in $F$. We update $F$ at each M20 iteration, keep statistical errors fixed and use the converged covariance for all models. With this prescription 170 of $10^5$ refits give a DESI fraction at least as large as the observed $35.5\%$.

\begin{table}[h!]
\caption{Sensitivity of the flat-$\Lambda$CDM median $H_0$ (in \kms) and the evidence ratios to the error model and sample.}
\label{tab:sens}
\centering\footnotesize\setlength{\tabcolsep}{4pt}
\begin{tabular}{lcrrr}
\hline\hline
 & & \multicolumn{3}{c}{$\logB$ relative to flat $\Lambda$CDM}\\
Variant & $H_0$ & iEdS($r^2$) & iEdS($a_{\rm ph}$) & CPL\\\hline
Baseline & 65.30 & $+0.009$ & $-0.002$ & $-0.066$ \\
DESI fractional & 66.84 & $-0.056$ & $-0.105$ & $-0.185$ \\
DESI one mode & 65.27 & $+0.011$ & $+0.001$ & $-0.063$ \\
Shared mode & 65.54 & $+0.035$ & $+0.042$ & $-0.009$ \\
BCG independent & 65.05 & $+0.011$ & $+0.002$ & $-0.062$ \\
Observed M20 & 63.33 & $+0.026$ & $+0.032$ & $-0.024$ \\
D4000 only & 67.01 & $-0.009$ & $-0.036$ & $-0.108$ \\
Reduced M20 & 65.15 & $+0.012$ & $+0.004$ & $-0.059$ \\
BOSS combined & 65.43 & $-0.047$ & $-0.084$ & $-0.162$ \\
Omit Simon & 63.38 & $+0.110$ & $+0.146$ & $+0.094$ \\
Omit Stern & 65.33 & $+0.007$ & $-0.005$ & $-0.069$ \\
Omit DESI & 69.00 & $-0.097$ & $-0.163$ & $-0.276$ \\
DESI statistical & 67.19 & $-0.168$ & $-0.288$ & $-0.392$ \\
\hline
\end{tabular}
\tablefoot{Each row uses the same priors and a common covariance for all four fits. We integrate by quadrature, including the baseline row. Small differences from Table~\ref{tab:results} reflect the numerical integration.}
\end{table}

In Table~\ref{tab:sens}, the one-mode variant treats the three DESI systematic errors as fully correlated. The shared mode links one calibration component across DESI and M20 while preserving the covariance within each block. The independent BCG variant replaces M20 for that datum with its published systematic error of $7.3$\,\kms.

We also scale M20 by the observed rates, restrict it to D4000, or remove it for the measurements of \citet{Moresco2015,Ratsimbazafy2017,Borghi2022,Tomasetti2023}, which already include systematic contributions (reduced M20). These last two tests and the sample omissions retain the full-sample reference curve.

The five BOSS estimates share a metallicity analysis. We replace all five with the single BC03 estimate $H(0.4293)=85.7\pm5.2$\,\kms\ from \citet[Table~3]{Moresco2016} and refit the reference. In the last row of Table~\ref{tab:sens} we retain DESI statistical errors alone. Even then the largest $|\logB|$ is $0.392$.

\end{appendix}

\end{document}